\documentclass[11pt,a4paper]{article}
\usepackage[T1]{fontenc}
\usepackage[utf8]{inputenc}
\usepackage[left=24mm,right=24mm,top=20mm,bottom=20mm]{geometry}
\usepackage{amsmath,amssymb,amsthm}
\usepackage{times,graphicx,booktabs}
\usepackage{float}
\usepackage[round,authoryear]{natbib}
\usepackage[hidelinks]{hyperref}
\hypersetup{pdftitle={A Square-Root Revenue Shortfall in First-Price Auctions},
  pdfauthor={Matthias Chemla},pdfsubject={Research preprint}}
\newcommand{\headingcolon}{\texorpdfstring{\,}{ }:}
\newtheoremstyle{colonplain}{}{}{\itshape}{}{\bfseries}{\headingcolon}{.5em}{}
\theoremstyle{colonplain}
\newtheorem{theorem}{Theorem}[section]

\newcommand{\statementpart}[2]{\noindent\hyperlink{proof.\thetheorem.#1}{\textnormal{\bfseries (#1) #2\headingcolon}}\enspace\ignorespaces}
\newcommand{\proofpart}[2]{\noindent\hypertarget{proof.\thetheorem.#1}{\textnormal{\bfseries (#1) #2\headingcolon}}\enspace\ignorespaces}

\title{A Square-Root Revenue Shortfall in First-Price Auctions}
\author{Matthias Chemla\\[2pt]
  \small \'Ecole normale sup\'erieure, Paris\\
  \small\href{mailto:matthias.chemla@ens.psl.eu}{matthias.chemla@ens.psl.eu}}
\date{\small December 2026}

\begin{document}
\maketitle
\begin{NoHyper}
\renewcommand{\thefootnote}{}
\footnotetext{I am very grateful to Dominik Peters for taking the time to comment on an earlier draft and for helping me clarify the motivation for this paper. All errors are my own.}
\end{NoHyper}
\begin{abstract}
Ipsen and Skoulakis (ICML 2026) conjecture a bound of \(O(1/k+\epsilon)\) on the expected revenue loss relative to the second-highest value in a first-price auction with known values, on the grid \(\{0,1/k,\ldots,1\}\) and with swap regret at most \(\epsilon\) per bidder. I give a counterexample with two bidders, both of value one. For \(\epsilon=1/k\), independent bids give an expected loss of at least \(2\sqrt{2/k}-4/k\). The largest loss in this case is \(\Theta(k^{-1/2})\).

I also give a bound for any number of bidders. It uses only the gains of the two bidders with the highest values when they raise their bids to a fixed floor. With two bidders of value \(M\) and continuous bids, the largest expected loss is \(2\sqrt{2M\epsilon}-2\epsilon\) for \(0\le\epsilon\le M/2\), and \(M\) for \(\epsilon\ge M/2\). On a grid of step \(\eta\) with at least two intervals up to \(M\), this maximum changes by at most \(2\eta\). At zero regret the difference is exactly \(2\eta\). The maximum on the grid is therefore of order \(\min\{M,\eta+\sqrt{M\epsilon}\}\), uniformly in \(\epsilon\).
\end{abstract}

\section{Introduction}
Consider a seller who repeatedly sells advertising space by a first-price auction. A lower bid saves the bidder money if she still wins, but it can also make her lose the auction. She could use an algorithm to adjust her bids from one auction to the next. Learning models have also been used to predict bids from past auctions, for instance by \citet{noti2021} on Bing Ads. From the seller's point of view, a question arises: if each participant has learned to bid quite well, what does this imply for the price the seller receives?

To study this question, I consider a single object and bidders with fixed values. Let \(M\) be the second-highest value. This is a good reference price: in a second-price auction, playing truthfully is an equilibrium, and in this situation, the seller receives exactly \(M\). In a first-price auction, the seller receives the highest bid, which I denote by \(H\). If \(H<M\), at least one losing bidder values the object above \(H\). With continuous bids, she could have won that auction at a profit by bidding strictly between \(H\) and \(M\). The difficulty is that a rule based on her own bid must also apply whenever she made the same bid and won. In those auctions she would have paid more. I ask how large the shortfall \((M-H)_+\) can be on average.

As in \citet{ipsen2026}, I measure how well a bidder has played by asking how much she could have gained by correcting her past bids. For example, she could replace every bid of 40 cents by a bid of 45 cents. She may choose a replacement for each bid, keeping the other bidders' offers fixed. A swap regret of at most \(\epsilon\) per auction means that even the best such rule would have increased her payoff by at most \(\epsilon\) on average. Why allow a positive \(\epsilon\)? On a finite set of bids, there are learning algorithms with sublinear swap regret \citep{blum2007}. We evaluate payoffs by averaging over the tie-breaking rule. If a bidder's total swap regret over \(T\) auctions is at most \(R(T)\), her average gain from any such correction is at most \(R(T)/T\). When this holds for each bidder, the empirical distribution of bids is an \(R(T)/T\)-correlated equilibrium in the sense defined below.

There is also a second quantity to take into account: if bids must be submitted in increments of one cent, a bidder who wants to beat 40 cents must offer at least 41 cents. The bid increment therefore determines which corrections are available in the first place. With bids on the grid \(\{0,1/k,\ldots,1\}\), the question is how the seller's expected shortfall depends on both \(1/k\) and \(\epsilon\).

\citet{ipsen2026} assume that values also lie on the grid, that bidders cannot bid above their values, and that ties are broken uniformly. Their Theorem~2.6 gives the revenue guarantee \(\mathbb{E}[H]\geq M-3/k-O(k^2\epsilon)\). On the other hand, their Theorem~2.8 states that, with two bidders of value one, there exists an \(\epsilon\)-correlated equilibrium for which the revenue shortfall is at least of order \(1/k+\epsilon\). In Section~5, they conjecture that this is the correct order. I interpret this as an upper bound of order \(1/k+\epsilon\) that holds for all \(\epsilon\)-correlated equilibria, uniformly in \(k\) and \(\epsilon\).

I give a counterexample to this conjecture. I consider the same case of two bidders of value one and take \(\epsilon=1/k\). Since \(H\leq M=1\), we have \(M-\mathbb{E}[H]=\mathbb{E}[(M-H)_+]\). Their conjecture would imply a shortfall of order at most \(1/k\). However, I show that independent bids already give a shortfall of order \(1/\sqrt{k}\). More precisely, the ratio of the largest possible shortfall to \(2/k\) is asymptotic to \(\sqrt{2k}\).

For the upper bound I fix a price \(r\). A bidder who was going to bid below \(r\) bids \(r\) instead, and a bidder at or above \(r\) keeps her bid. If \(r\) is above the winning bid, this change would make her win. Applying the calculation separately to the two bidders with the highest values gives the bound in Theorem~\ref{thm:certificate}. On the grid \(\{0,1/k,\ldots,1\}\), if each bidder has swap regret at most \(\epsilon\), the bound is \(O(1/k+\sqrt{\epsilon})\), for any number of bidders. For every \(k\ge2\) and \(0\le\epsilon\le1\), two bidders of value one suffice to attain this order.

For two bidders of equal value, the continuous construction is the two-firm example of \citet{baye2004}, written in terms of bids. I show that allowing correlated bids cannot give a larger expected shortfall, and I give a separate construction on the grid.

For a numerical example, take two bidders of value one and continuous bids. In the construction below for \(\epsilon=0.005\), each bidder bids zero with probability \(0.1\), independently of the other. A zero bid gives her \(0.05\) on average, since she can only win a tie. If she changes it to \(0.9\), she wins with probability one and gets \(0.1\). On every other recommended bid she already plays a best response. Her gain, averaged over all bids, is \(0.1(0.1-0.05)=0.005\). The seller receives \(0.81\) on average.

\section{Bounds on the revenue shortfall}
\label{sec:structure}

We number the \(N\ge2\) bidders in decreasing order of their values, \(v_1\ge v_2\ge\cdots\ge v_N\ge0\), and let \(M=v_2>0\). These values are fixed. Bidder \(i\) can bid any \(b_i\in[0,v_i]\) in the continuous case. In the discrete case we take the multiples of \(\eta>0\) in this interval and assume that each \(v_i\) is on the grid. In both cases we denote the set of bids by \(\mathcal B_i\). The winner pays \(H=\max_i b_i\). When several bidders bid \(H\), we draw the winner uniformly among them. If \(\kappa_i(b)\) denotes the probability that \(i\) wins at \(b\), her expected payoff is \(u_i(b)=(v_i-b_i)\kappa_i(b)\).

Take a joint distribution \(\mu\) of the bid recommendations. Bidder \(i\) observes her own recommended bid \(b_i\). The other bidders' recommendations can be correlated with \(b_i\), so this observation may give her some information about them. She can choose a different bid \(\phi(b_i)\) for each recommendation. We denote her \emph{full swap gap} by
\begin{equation}
s_i=\sup_{\phi:\mathcal B_i\to\mathcal B_i}
\mathbb E_\mu[ u_i(\phi(b_i),b_{-i})-u_i(b)],
\label{eq:swapgap}
\end{equation}
where the supremum is over measurable maps \(\phi\). The distribution \(\mu\) is an \(\epsilon\)-correlated equilibrium if \(s_i\le\epsilon\) for each bidder \citep[Definition~2.2]{ipsen2026}.

For \(i=1,2\), fix a bid \(r\in[0,M]\) in \(\mathcal B_i\). Bidder \(i\) keeps the same bid if it is at least \(r\) and otherwise changes her bid to \(r\). We call \(r\) a floor and we write \(e_i\) for the supremum of the gain in \eqref{eq:swapgap} over only floor functions. The choice \(r=0\) has gain zero, and every floor defines a measurable function \(\phi\), so \(0\le e_i\le s_i\). Let
\[
 E=e_1+e_2,\qquad D=\mathbb E_\mu[(M-H)_+],\qquad y_+=\max\{y,0\}.
\]
Since \(M-H\le(M-H)_+\), we have \(\mathbb E_\mu H\ge M-D\). With two bidders of value \(M\), we always have \(H\le M\) (because neither bidder can bid above her value), so \(D=M-\mathbb E_\mu H\). For this case let \(F_0(\epsilon)\) denote the largest \(D\) with continuous bids and \(s_1,s_2\le\epsilon\). For \(u\ge0\), let
\[
 h_M(u)=M-(\sqrt M-\sqrt u)_+^2
 =\begin{cases}2\sqrt{Mu}-u,& 0\le u\le M,\\ M,&u\ge M.\end{cases}
\]

\begin{theorem}[Revenue from floor deviations]
\label{thm:certificate}
In (C) and (D), all bidders other than bidders \(1\) and \(2\) may bid arbitrarily in their respective sets \(\mathcal B_i\).

\statementpart{C}{Continuous bids}
We have \(D\le h_M(E)\), so \(D=O(\sqrt{ME})\).

\statementpart{D}{Discrete bids}
On a grid of step \(\eta\),
\[
 D\le\min\{M,h_M(E)+2\eta\}\le 2\eta+2\sqrt{ME}.
\]
Therefore \(D=O(\eta+\sqrt{ME})\).

\statementpart{A}{Attainment in the continuous case}
When \(N=2\) and \(v_1=v_2=M\), independent bids attain \(F_0(\epsilon)=h_M(2\epsilon)\) for every \(\epsilon\ge0\). For \(0<\epsilon\le M/2\), this gives \(F_0(\epsilon)=\Theta(\sqrt{M\epsilon})\).
\end{theorem}

\begin{proof}
We first calculate the gain from a floor for both (C) and (D). Fix the bids \(b\) and put \(x=M-H(b)\). We keep the sign of \(x\) in the calculation, since the first bidder can bid above \(M\). For \(i=1,2\), put \(d_i=v_i-M\), which is nonnegative in both cases. Given a feasible \(q\in[0,M]\), denote by \(G_i(q;b)\) the gain of bidder \(i\) when she bids \(\max\{b_i,M-q\}\) and all other bidders keep their bids.

Take first \(q<x\), so that \(M-q>H(b)\). If bidder \(i\) changes her bid, she wins with probability one and her payoff is \(v_i-(M-q)=d_i+q\). Before the change she won with probability \(\kappa_i=\kappa_i(b)\). Whenever this probability is positive her bid must be \(H(b)\), giving her \(v_i-H(b)=x+d_i\) in case of a win. Thus her original expected payoff is \(\kappa_i(x+d_i)\). Making this calculation once for bidder 1 and once for bidder 2 gives
\begin{align*}
  G_1(q;b)+G_2(q;b)
  &=\sum_{i=1}^2\bigl[d_i+q-\kappa_i(x+d_i)\bigr]\\
  &=2q-x(\kappa_1+\kappa_2)
    +(1-\kappa_1)d_1+(1-\kappa_2)d_2\\
  &\ge 2q-x .
\end{align*}
The last inequality follows from \(x>0\), \(d_i\ge0\) and \(\kappa_1+\kappa_2\le1\), since there is only one winner. For \(q=x\) we have \(M-q=H(b)\). A bidder at \(H(b)\) keeps her bid. A bidder below \(H(b)\) can join the tie and pays at most her value if she wins. In both cases the gain is nonnegative. For \(q>x\), raising a bid below \(H(b)\) to the floor still leaves it below \(H(b)\). Both gains are zero in this case. The idea of using upward deviations comes from \citet{feldman2016} and \citet{bergemann2017}.

For each \(q\) the definition of \(e_i\) gives \(\mathbb E_\mu G_i(q;b)\le e_i\). If we choose \(q\) independently of the bids, this inequality still holds on average over \(q\), so the expected sum of the two gains is at most \(E=e_1+e_2\).

\proofpart{C}{Continuous bids}
Fix \(0<a<M\) and choose \(q\) uniformly on \([a,M]\). Consider again a fixed profile \(b\), with \(x>a\). For \(q>x\) both gains are zero, so it suffices to integrate up to \(x\). The point \(q=x\) has probability zero. Averaging over \(q\) gives
\[
\mathbb E_q[G_1+G_2] \ge
\frac{1}{M-a}\int_a^x(2q-x)\,dq
=\frac{[q^2-xq]_a^x}{M-a}
=\frac{a(x-a)}{M-a}.
\]
For \(x\le a\) the mean gain is nonnegative so $\mathbb E_q[G_1+G_2] \ge 0$. Taking the expectation over $\mu$ gives

\[
E \geq \mathbb{E}_\mu\!\left[\mathbb{E}_q[G_1+G_2]\right]
\geq
\mathbb{E}_\mu\!\left[
\begin{cases}
\dfrac{a(x-a)}{M-a}, & x>a,\\[6pt]
0, & x\leq a.
\end{cases}
\right]
\]

so, writing the last term with a positive part, we get
\[
 E\ge \frac{a}{M-a}\mathbb E_\mu[(x-a)_+].
\]
Since \(x_+\le a+(x-a)_+\), we have
\[
 D=\mathbb E_\mu[x_+]
   \le a+\frac{M-a}{a}E
   =a+\frac{ME}{a}-E .
\]

For \(0<E<M\), choose \(a=\sqrt{ME}\), which belongs to \((0,M)\). Substituting this choice gives
\[
D\leq 2\sqrt{ME}-E=h_M(E).
\]
For \(E=0\), we have \(D\leq a\) for every \(0<a<M\). Letting \(a\) tend to zero gives \(D=0=h_M(0)\). For \(E\geq M\), the trivial bound \(D\leq M=h_M(E)\) applies. In all three cases, \(h_M(E)\leq 2\sqrt{ME}\), which gives the rate in (C).

\proofpart{D}{Discrete bids}
Suppose that bids lie on the grid and that $M=J\eta$. For $J\geq 3$, fix a grid point $a$ with $\eta<a<M$. Draw $q$ uniformly from $\{a,a+\eta,\ldots,M-\eta\}$, independently of the bids. This set contains $(M-a)/\eta$ points.

Fix a bid profile with $x>a$. Since both $x$ and $a$ are grid points, we can write $x=a+n\eta$, where $n=(x-a)/\eta$ is a positive integer. The possible values of $q$ strictly below $x$ are $q=a+\ell\eta$ for $0\leq\ell<n$. For these values, we have $G_1+G_2\geq 2q-x$. Summing these lower bounds gives
\[
\begin{aligned}
\sum_{\ell=0}^{n-1}[2(a+\ell\eta)-x]
&=n(2a-x)+\eta n(n-1)\\
&=n(a-\eta),
\end{aligned}
\]
where the last equality comes from $n\eta=x-a$.

If \(q=x\) is in the set, we may omit its nonnegative contribution to get a lower bound. For \(q>x\) both gains are zero. Dividing the sum by the total number $(M-a)/\eta$ of possible thresholds, we obtain
\[
\mathbb{E}_q[G_1+G_2]
\geq \frac{\eta n(a-\eta)}{M-a}
=\frac{(x-a)(a-\eta)}{M-a}.
\]
For $x\leq a$, every possible threshold satisfies $q\geq x$, so the mean gain is nonnegative. Combining the two cases gives
\[
\mathbb{E}_q[G_1+G_2]
\geq \frac{a-\eta}{M-a}(x-a)_+.
\]

Taking the expectation over $\mu$ and using the definition of $E=e_1+e_2$, we obtain
\[
E
\geq \mathbb{E}_\mu\!\left[
    \mathbb{E}_q[G_1+G_2]\right]
\geq \frac{a-\eta}{M-a}
    \mathbb{E}_\mu[(x-a)_+].
\]
Since $a>\eta$, we can rearrange this inequality. Using $x_+\leq a+(x-a)_+$ then gives
\[
D=\mathbb{E}_\mu[x_+]
\leq a+\mathbb{E}_\mu[(x-a)_+]
\leq a+\frac{M-a}{a-\eta}E.
\]

Set $d=a-\eta$ and $L=M-\eta$. Since $a=d+\eta$ and $M-a=L-d$, the inequality becomes
\begin{equation}
D\leq \eta+d+\frac{LE}{d}-E,\label{eq:gridfloor}
\qquad d\in\{\eta,2\eta,\ldots,L\}.
\end{equation}
The preceding calculation establishes \eqref{eq:gridfloor} for $d<L$. At $d=L$, its right-hand side equals $\eta+L=M$, so \eqref{eq:gridfloor} also holds by the trivial bound $D\leq M$. This covers the case $J=2$, for which $d=L=\eta$ is the only possible choice.

For $0<E\leq L$, the continuous minimizer of $d+LE/d$ is $\sqrt{LE}$. Since $\sqrt{LE}\leq L$, we can choose $d$ to be the smallest grid point at or above $\sqrt{LE}$:
\[
d=\eta\left\lceil\frac{\sqrt{LE}}{\eta}\right\rceil.
\]
By construction,
\[
\sqrt{LE}\leq d<\sqrt{LE}+\eta,
\qquad
\frac{LE}{d}\leq\sqrt{LE}.
\]
Substituting these inequalities into \eqref{eq:gridfloor} yields
\[
\begin{aligned}
D
&\leq \eta+(\sqrt{LE}+\eta)+\sqrt{LE}-E\\
&=2\eta+2\sqrt{LE}-E\\
&\leq 2\eta+2\sqrt{ME}-E\\
&=2\eta+h_M(E),
\end{aligned}
\]
where we used $L\leq M$ and $E<M$.

For $E=0$, choosing $d=\eta$ in \eqref{eq:gridfloor} gives $D\leq 2\eta$. For $L<E<M$, we have
\[
h_M(E)=2\sqrt{ME}-E
\geq E>L=M-\eta,
\]
so the trivial bound $D\leq M$ implies $D\leq 2\eta+h_M(E)$. When $E\geq M$, we have $h_M(E)=M$, and the same trivial bound suffices. Finally, for $J=1$, we have $D\leq M=\eta$, which also gives the desired bound.

Combining $D\leq M$ with $D\leq h_M(E)+2\eta$, we conclude that
\[
D\leq \min\{M,h_M(E)+2\eta\}
\leq 2\eta+2\sqrt{ME}.
\]

\proofpart{A}{Attainment in the continuous case}
First, for any joint distribution satisfying \(s_1,s_2\le\epsilon\),
\[
 E=e_1+e_2\le s_1+s_2\le 2\epsilon.
\]
Since \(h_M(u)=M-(\sqrt M-\sqrt u)_+^2\) is nondecreasing, part (C) gives \(D\le h_M(E)\le h_M(2\epsilon)\). It remains to attain this bound.

Let both bidders have value \(M\) and put \(P_i=M-b_i\). The bidder with the smaller \(P_i\) wins and receives \(P_i\). Fix \(0<a<M\) and draw \(P_1,P_2\) independently with
\[
 \Pr(P_i\ge p)=\min\{1,a/p\},\qquad 0<p\le M.
\]
This is the two-firm distribution of \citet{baye2004}, with the monopoly price at the upper endpoint.

Write \(j\) for the other bidder. For \(a\le p<M\), a tie has probability zero. The expected payoff is \(p\Pr(P_j>p)=p(a/p)=a\). Below \(a\) the bidder wins for sure and receives \(p\). At \(M\) the rival has an atom of size \(a/M\). To win with \(p=M\) the bidder needs the rival to draw \(M\) and then has probability \(1/2\) of winning the tie, which gives \(M(a/M)/2=a/2\).

After any recommendation the rival still has the same distribution by independence. The most the bidder can earn by changing her bid is thus \(a\) in expectation. She can earn \(a\) using just the floor \(b_i\mapsto\max\{b_i,M-a\}\). Indeed, \(P_i\ge a\) on the support, so \(b_i\le M-a\) and this floor always gives the price \(a\).

Only the recommendation \(p=M\) leaves room for a gain. It occurs with probability \(a/M\), so its contribution to the swap gap is \((a/M)(a-a/2)=a^2/(2M)\).

For the original bids we have \(M-H=\min(P_1,P_2)\). Integrating the probability that both \(P_1\) and \(P_2\) are at least \(p\) gives
\begin{align*}
 D&=\int_0^M \Pr(P_1\ge p)\Pr(P_2\ge p)\,dp\\
  &=a+a^2\int_a^M p^{-2}\,dp
   =a+a^2(1/a-1/M)=2a-a^2/M .
\end{align*}
Whoever wins has value \(M\) and pays \(H\), so the two payoffs sum to \(M-H\) even when the bids are equal. By symmetry each bidder receives \(D/2\) in expectation. Subtracting this from \(a\) gives the same gain for the best floor and for the best swap,
\[
 e_i=s_i=a-D/2=\frac{a^2}{2M}.
\]
Taking \(a=\sqrt{2M\epsilon}\) for \(0<\epsilon<M/2\) gives \(D=2\sqrt{2M\epsilon}-2\epsilon=h_M(2\epsilon)\). At \(\epsilon=0\), the profile in which both bidders bid \(M\) has \(D=0\) and zero regret. For \(\epsilon\ge M/2\), let both bidders bid zero. Each then earns \(M/2\). A strictly positive bid \(b\) wins for certain and earns \(M-b\). As \(b\downarrow0\) the payoff tends to \(M\), so the swap gap is \(M/2\) and \(D=M\). For \(0<\epsilon\le M/2\), use \(\sqrt{Mu}\le h_M(u)\le2\sqrt{Mu}\) with \(u=2\epsilon\) to obtain the rate in (A).
\end{proof}

In particular \(F_0(\epsilon)\sim 2\sqrt{2M\epsilon}\) as \(\epsilon/M\to0\). In the example from the introduction, \(M=1\) and \(a=0.1\), so \(a^2/2=0.005\) and \(1-(2a-a^2)=0.81\).

\paragraph{Bids on a grid\headingcolon}
We still take \(N=2\) and \(v_1=v_2=M\). The bids are now multiples of \(\eta\). We write \(F_\eta(\epsilon)\) for the supremum of \(D=M-\mathbb E H\) over joint bid distributions on this grid with \(s_1,s_2\le\epsilon\). This supremum is attained. Indeed, the grid is finite, so there are only finitely many swap inequalities, each linear in the joint probabilities. The feasible set is closed in the probability simplex and contains the profile \(b_1=b_2=M\). The objective is linear, so it attains its maximum on this compact set.

\begin{theorem}[Uniform approximation of the grid frontier]
\label{thm:gridfrontier}
Suppose that \(M=J\eta\) with \(J\ge2\).

\statementpart{B}{Bounds on the grid}
For every \(\epsilon\ge0\),
\begin{equation}
 \max\{2\eta,h_M(2\epsilon)-2\eta\}
 \le F_\eta(\epsilon)
 \le \min\{M,h_M(2\epsilon)+2\eta\}.
 \label{eq:gridfrontier}
\end{equation}
For each \(\epsilon\) there are independent bids with expected loss at least the left-hand side.

\statementpart{G}{Gap between the two frontiers}
At \(\epsilon=0\) the difference between the grid and continuous values is \(2\eta\), and hence
\[
 \sup_{\epsilon\ge0}|F_\eta(\epsilon)-F_0(\epsilon)|=2\eta.
\]

\statementpart{R}{Rates}
Uniformly over \(\epsilon\ge0\) and \(M=J\eta\) with \(J\ge2\),
\begin{equation}
 F_\eta(\epsilon)=F_0(\epsilon)+O(\eta),\qquad
 F_\eta(\epsilon)=\Theta\!\left(\min\{M,\eta+\sqrt{M\epsilon}\}\right).
 \label{eq:gridrate}
\end{equation}
\end{theorem}

\begin{proof}
\proofpart{B}{Bounds on the grid}
For the upper bound we apply Theorem~\ref{thm:certificate}(D) with \(E\le2\epsilon\), using that \(h_M\) is nondecreasing.

For the lower bound, write \(p=j\eta=M-b\) for a reversed price. The lower price wins, as in the two-firm Bertrand example of \citet{baye2004}. Write \(S_j=\Pr(P_i\ge j\eta)\) for the tail of the distribution we want to construct. Against an independent draw from this distribution, the probability of winning at \(j\eta<M\) is \((S_j+S_{j+1})/2\). To have the same payoff at all prices in the support below \(M\), we therefore need \(S_j+S_{j+1}\) to be proportional to \(1/j\) for these prices.

For \(j\ge1\), let
\[
 I_j=\int_0^1\frac{t^{j-1}}{1+t}\,dt .
\]
The integrand is positive on \((0,1)\) and decreases there when \(j\) increases. Therefore \(I_{j+1}<I_j\). Adding two terms gives
\[
 I_j+I_{j+1}
   =\int_0^1\frac{t^{j-1}(1+t)}{1+t}\,dt=\frac1j .
\]
For every integer \(m\ge1\), let \(a_m=\eta/(2I_m)\). We will use
\[
 (m-1)\eta\le a_m\le m\eta,\qquad
 0<a_{m+1}-a_m\le\eta.
\]
For the upper bound on \(a_m\) we use \(1/(1+t)\ge1/2\) on \([0,1]\), so that \(I_m\ge\frac12\int_0^1t^{m-1}\,dt=1/(2m)\). For the lower bound, take \(m\ge2\) and use \(t/(1+t)\le1/2\) on the same interval,
\[
 I_m=\int_0^1t^{m-2}\frac{t}{1+t}\,dt
 \le\frac12\int_0^1t^{m-2}\,dt=\frac1{2(m-1)} .
\]
For \(m=1\) the lower bound on \(a_m\) is zero.

For the difference \(a_{m+1}-a_m\), integrate the derivative of \(t^m/(1+t)\) from zero to one. Its integral is \(1/2\), so
\[
 \frac12=mI_m-\int_0^1\frac{t^m}{(1+t)^2}\,dt .
\]
Let \(Z_m\) have density \(t^{m-1}/[(1+t)I_m]\) on \((0,1)\), and put \(f(t)=t/(1+t)\). Dividing by \(I_m\) gives \(a_m/\eta=m-\mathbb E[f(Z_m)]\). The density of \(Z_{m+1}\) is that of \(Z_m\) multiplied by \(t/\mathbb E[Z_m]\). Thus
\[
 \mathbb E[f(Z_{m+1})]-\mathbb E[f(Z_m)]
 =\frac{\operatorname{Cov}(Z_m,f(Z_m))}{\mathbb E[Z_m]}\ge0 .
\]
For the sign, take an independent copy \(Z'_m\). Twice the covariance equals \(\mathbb E[(Z_m-Z'_m)(f(Z_m)-f(Z'_m))]\). The two differences have the same sign because \(f\) is increasing. Going back to \(a_m\) we get \((a_{m+1}-a_m)/\eta=1-[\mathbb E[ f(Z_{m+1})]-\mathbb E[f(Z_m)]] \le1\). Also \(a_{m+1}>a_m\) because \(I_{m+1}<I_m\).

Now fix \(1\le m\le J-1\) and let the two bidders draw their prices independently, with tails
\[
 S_j=\Pr(P_i\ge j\eta)=
 \begin{cases}
 1,&0\le j\le m,\\
 I_j/I_m,&m<j\le J .
 \end{cases}
\]
The mass at \(j\eta\) is \(S_j-S_{j+1}\) for \(j<J\). All the remaining mass, \(S_J\), is at \(M=J\eta\). For \(m\le j<J\), a bidder wins against a rival price above \(j\eta\), and wins half the time against the same price. Her expected utility is

\[
\begin{aligned}
U(j\eta)
&=j\eta\left(
\Pr(P_{-i}>j\eta)
+\frac12\Pr(P_{-i}=j\eta)
\right)\\
&=j\eta\left(S_{j+1}+\frac{S_j-S_{j+1}}{2}\right)\\
&=\frac{j\eta}{2I_m}(I_j+I_{j+1})\\
&=\frac{\eta}{2I_m}=a_m.
\end{aligned}
\]

For \(j<m\) the bidder is sure to win, but her payoff is only \(j\eta\), which is at most \((m-1)\eta\le a_m\). At \(j=J\) she wins only if the rival also draws \(M\) and she gets the object in the tie. The expected payoff is then \(MS_J/2\).

Put \(S_{J+1}^{\circ}=I_{J+1}/I_m\). By the identity for \(I_J+I_{J+1}\), we can write \(a_m=M(S_J+S_{J+1}^{\circ})/2\). Subtracting \(MS_J/2\) leaves \(MS_{J+1}^{\circ}/2\). This is what the bidder gains by changing the recommendation \(p=M\) to \(p=m\eta\). By independence the best payoff conditional on any recommendation is still \(a_m\). All the other prices in the support already give \(a_m\), so it remains to multiply the gain at \(M\) by its probability \(S_J\). Thus the full swap gap of each bidder is \(\epsilon_m\) below, where the inequality follows from \(xy\le ((x+y)/2)^2\) for \(x,y\ge0\).
\[
 \epsilon_m=S_J\,\frac{M S_{J+1}^{\circ}}2
 \le \frac M2\left(\frac{S_J+S_{J+1}^{\circ}}2\right)^2
 =\frac{a_m^2}{2M}.
\]
Each bidder earns \(a_m-\epsilon_m\), and their utilities sum to the revenue shortfall. Hence \(D=2(a_m-\epsilon_m)\ge2a_m-a_m^2/M\).

Fix \(0<\epsilon\le M/2\). To choose \(m\), put \(a_*=\sqrt{2M\epsilon}\) and \(h(a)=2a-a^2/M\), so that \(h(a_*)=h_M(2\epsilon)\). If \(a_*\ge a_1\), take the largest \(m\le J-1\) with \(a_m\le a_*\). With this choice \(\epsilon_m\le a_m^2/(2M)\le\epsilon\), as required. If \(m<J-1\), the next cutoff exists and \(a_m\le a_*<a_{m+1}\le a_m+\eta\). The difference in shortfall then satisfies
\[
 h(a_*)-h(a_m)=(a_*-a_m)\left(2-\frac{a_*+a_m}{M}\right)\le2\eta .
\]
For \(m=J-1\) we have reached the last cutoff. Here \(h(a_*)\le h(M)\) and \(a_m\ge(J-2)\eta=M-2\eta\), so
\[
 h(a_*)-h(a_m)\le M-h(a_m)
   =\frac{(M-a_m)^2}{M}\le\frac{4\eta^2}{M}\le2\eta ,
\]
where the last inequality uses \(J\ge2\). Finally, if \(a_*<a_1\), then \(h(a_*)\le2a_*<2a_1\le2\eta\), so the lower bound \(h_M(2\epsilon)-2\eta\) is already nonpositive.

To get the other term \(2\eta\) in the lower bound, take both bids equal to \(M-2\eta\). Each bidder receives \((2\eta)/2=\eta\). A lower bid loses. A higher bid wins but costs at least \(M-\eta\), so it leaves a payoff of at most \(\eta\). So $(M-2\eta,M-2\eta)$ is a pure Nash equilibrium, and it gives a shortfall of \(2\eta\) for any budget, including zero.

For \(\epsilon\ge M/2\) take \(b_1=b_2=0\). Each bidder receives \(M/2\), and no bid can give more than \(M\). The gain is therefore at most \(M/2\le\epsilon\). This gives \(D=M\).

Combining the two constructions, we get
\[
F_\eta(\epsilon)\geq
\max\{2\eta,h_M(2\epsilon)-2\eta\}
\]
for every $\epsilon\geq 0$. Choosing the construction with the larger shortfall proves \eqref{eq:gridfrontier} with independent bids.

\proofpart{G}{Gap between the two frontiers}
Since \(F_0(\epsilon)=h_M(2\epsilon)\) by Theorem~\ref{thm:certificate}(A), the two bounds in \eqref{eq:gridfrontier} give \(\lvert F_\eta(\epsilon)-F_0(\epsilon)\rvert\le2\eta\) at every budget. Equality holds at \(\epsilon=0\), since \(F_\eta(0)=2\eta\) and \(F_0(0)=0\).

\proofpart{R}{Rates}
The first estimate in \eqref{eq:gridrate} comes directly from (G). For the second one we have by \eqref{eq:gridfrontier}, \(2\eta\le F_\eta(\epsilon)\) and \(h_M(2\epsilon)\le F_\eta(\epsilon)+2\eta\le2F_\eta(\epsilon)\). Adding the inequalities \(2\eta\le F_\eta(\epsilon)\) and \(h_M(2\epsilon)\le2F_\eta(\epsilon)\), we get \(h_M(2\epsilon)+2\eta\le3F_\eta(\epsilon)\). We have proved
\[
 \frac{h_M(2\epsilon)+2\eta}{3}\le F_\eta(\epsilon)\le\min\{M,h_M(2\epsilon)+2\eta\}.
\]
We now need to use \(\min\{M,\sqrt{M\epsilon}\}\le h_M(2\epsilon)\le 2\sqrt{2M\epsilon}\), which comes from the definition of \(h_M\). For \(\epsilon\le\eta^2/M\) we have \(\sqrt{M\epsilon}\le\eta\), so \(F_\eta(\epsilon)\) has order \(\eta\). For \(\eta^2/M\le\epsilon\le M/2\) the larger term is \(\sqrt{M\epsilon}\), and \(F_\eta(\epsilon)\) has this order. For \(\epsilon\ge M/2\) both bidders can bid zero, so \(F_\eta(\epsilon)=M\).
\end{proof}

\paragraph{Counterexample to the conjecture of Ipsen and Skoulakis\headingcolon}
Take \(M=1\) and \(\epsilon=\eta=1/k\) for an integer \(k\ge2\). Substituting \(h_1(2/k)=2\sqrt{2/k}-2/k\) in Theorem~\ref{thm:gridfrontier}, we get
\[
  2\sqrt{2/k}-4/k \ \le\ F_{1/k}(1/k)\ \le\ 2\sqrt{2/k}.
\]
Independent bids suffice for the lower bound. The largest loss is therefore \(2\sqrt{2/k}+O(k^{-1})\). The uniform bound suggested by \citet[Section~5]{ipsen2026} would instead give \(O(1/k+\epsilon)\). For our choice of \(\epsilon\) this sum is \(2/k\). Dividing by it, we obtain
\[
 \sqrt{2k}-2\ \le\ \frac{F_{1/k}(1/k)}{2/k}\ \le\ \sqrt{2k}.
\]
The left-hand side tends to infinity with \(k\). Thus a bound of the form \(C(1/k+\epsilon)\) fails for every fixed \(C\). This concerns the set of \(\epsilon\)-correlated equilibria. It leaves open whether a particular learning algorithm approaches these distributions.

\section*{Use of generative AI}
OpenAI Astra 6.2 helped me write this draft and contributed substantially to deriving the proofs and identifying related work. I take entire responsibility for the paper and any errors.

\bibliographystyle{plainnat}
\bibliography{references}

\end{document}